%% file: main.tex
\documentclass[a4paper, 10pt, twocolumn]{article} 
\input{gamma26-template}

\usepackage{makecell}

\title{
    Mrk~421 in its faintest phase: a state-by-state SSC view of the 2015--2016 campaign
}

\author{
	\authorstyle{Bakshi, C.\textcolor{GammaDarkGreen}{\textsuperscript{1}}, Terzi\'c, T.\textcolor{GammaDarkGreen}{\textsuperscript{2}} and Majumdar, P.\textcolor{GammaDarkGreen}{\textsuperscript{1}} \onbehalf{for the MAGIC Collaboration} with Banerjee, B.\textcolor{GammaDarkGreen}{\textsuperscript{3}} and Tramacere, A.\textcolor{GammaDarkGreen}{\textsuperscript{4}}}
	\newline\newline
    {\footnotesize
        \textsuperscript{\color{GammaDarkGreen}1}\institution{Saha Institute of Nuclear Physics, A CI of Homi Bhabha National Institute, Kolkata, India.}\\
        \textsuperscript{\color{GammaDarkGreen}2}\institution{University of Rijeka, Radmile Matejcic 2, 51000 Rijeka, Croatia.}\\
        \textsuperscript{\color{GammaDarkGreen}3}\institution{Gran Sasso Science Institute (GSSI), I-67100 L'Aquila, Italy.}\\
        \textsuperscript{\color{GammaDarkGreen}4}\institution{University of Geneva, Chemin d'Ecogia 16, CH-1290 Versoix, Switzerland.}\\
        Contact: chitranshi.bakshi@saha.ac.in
    }\\
}

\date{31st December 2026}
\newcommand{\website}{\href{https://plan.events.mpg.de/event/543/}{Proceedings of the 9th Heidelberg Gamma-Ray Symposium}} 

\begin{document}
\sansmath\maketitle
\thispagestyle{fancy}

\lettrineabstract{Mrk 421, a nearby and TeV-bright blazar, is usually characterised through its outbursts. Here we turn to the exceptionally faint phase of 2015--2016, when both the X-ray and the very-high-energy (VHE, E > 100 GeV) fluxes were observed at one of the lowest levels ever seen in the source, while a dense broadband monitoring programme was running. The aim is to test whether the jet stays in one single configuration throughout this quiet phase, or passes through several distinct ones. We employ a Bayesian Blocks partition of the GeV light curve from Fermi-LAT, which defines intervals of distinct flux. For those intervals that also have MAGIC data on at least one night plus a close Swift-XRT pointing, we assemble a radio-to-TeV SED around the faintest TeV night. Each SED is then fitted on its own with a single-zone synchrotron self-Compton model. We describe here the data selection and the modelling strategy; the detailed outcome of the fits will be given in a dedicated paper, which is under preparation.}

\section{Motivation}
Mrk~421 ($z=0.0308$) is a high-synchrotron-peaked BL~Lac object, and ranks among the nearest and best-monitored blazars. Its spectral energy distribution (SED) shows two humps: a synchrotron one reaching the X-ray band, and a second one at GeV--TeV energies, commonly ascribed to the up-scattering of the synchrotron photons by the same electrons (synchrotron self-Compton, SSC; \cite{Tramacere2009,Acciari2021}).

Because the source is bright during outbursts, a large part of the literature deals with those episodes. They are well suited to study fast acceleration and cooling, but their rapid and complex evolution makes it hard to separate what the jet does continuously from what the flare adds on top. Quiet periods are the natural complement, since they fix the level to which the source returns between outbursts and thus provide the reference for any flare model.

Between 2015 and 2016 the source remained at one of its faintest levels in X-rays and in VHE $\gamma$ rays, and a joint effort of many instruments followed it for more than a year and a half \cite{Acciari2021}. That study characterised the light curves and their cross-band correlations. In the current work, we explore a physical interpretation of how the emitting region itself behaves from one epoch to the next. To do so, we split the campaign into objectively defined intervals and model each of them with the same SSC set-up, so that the fitted parameters can be compared like for like.

\section{Data}
\label{sec:data}
We use the multiband products of the campaign, which ran from November 2014 to June 2016 \cite{Acciari2021}:

\begin{itemize}
    \item \textbf{Radio:} 15-GHz data from OVRO and 37-GHz data from Mets\"ahovi \cite{Richards2011,Terasranta1998}.
    \item \textbf{Optical and UV:} R-band photometry (including KVA) and the three \textit{Swift}-UVOT UV filters \cite{Roming2005}, both corrected for Galactic extinction, the optical also for the host galaxy.
    \item \textbf{X-rays:} \textit{Swift}-XRT spectra between 0.3 and 10~keV \cite{Burrows2005,Evans2009}, fitted with an absorbed log-parabola.
    \item \textbf{GeV:} \textit{Fermi}-LAT \cite{Atwood2009} from 0.3 to 300~GeV, binned in 3-day intervals for the light curve ($>0.3$~GeV).
    \item \textbf{VHE:} 61 nights recorded by MAGIC \cite{Aleksic2016} from January 2015 to May 2016. Spectra are de-absorbed with the EBL model of \cite{Dominguez2011}.
\end{itemize}

\section{From light curve to SEDs}
\label{sec:bb}
\subsection{Defining states with Bayesian Blocks}
LAT is the only instrument that watches the source without gaps throughout the period, so its GeV record serves as the reference clock for our states. The Bayesian Blocks method \cite{Scargle2013} cuts a series into stretches whose flux is compatible with a constant value, given the measurement errors. A single parameter, the false-alarm probability $p_0$, sets how easily an additional cut is accepted.

\begin{figure*}[t]
    \centering
    \includegraphics[width=0.88\textwidth]{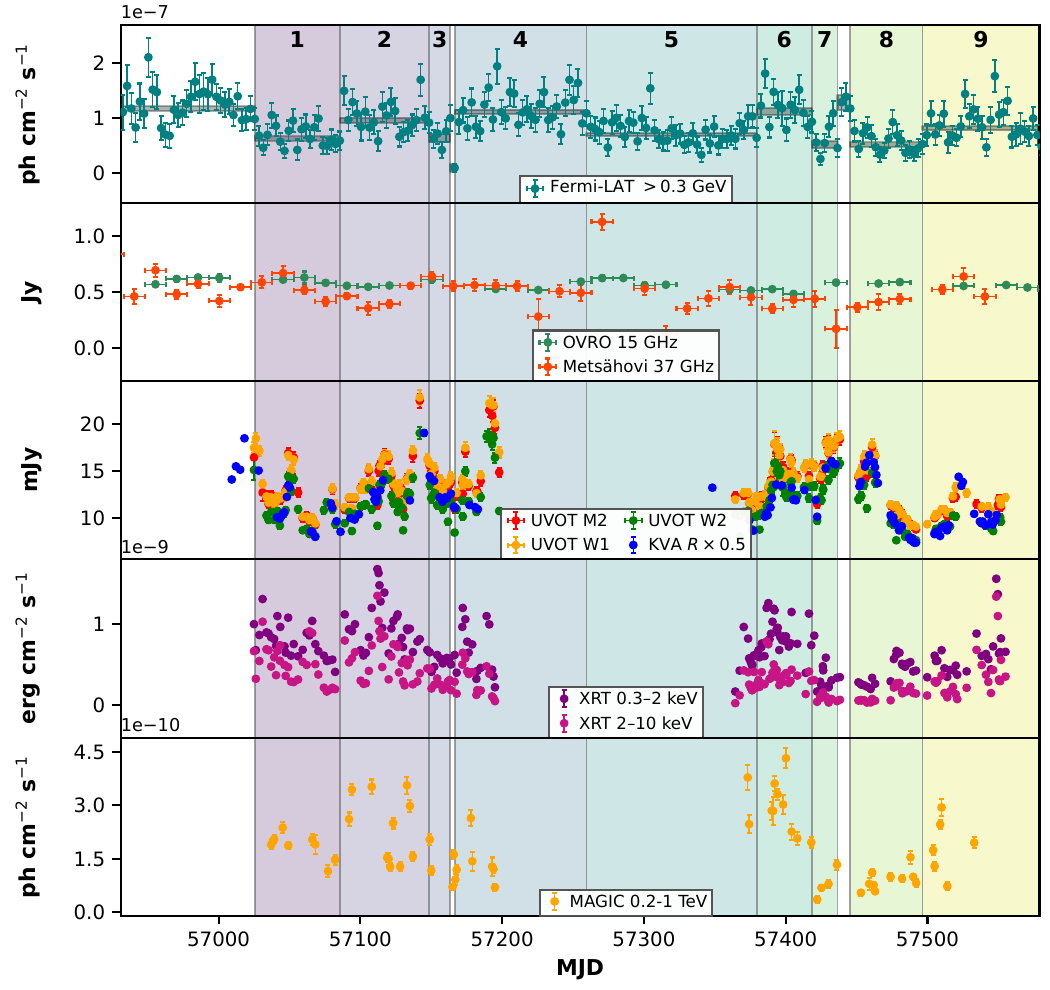}
    \caption{Time series of Mrk~421 during the campaign. Panels, top to bottom: \textit{Fermi}-LAT ($>0.3$~GeV; grey lines mark the block averages), radio, optical/UV, X-rays, and MAGIC (0.2--1~TeV). Coloured bands labelled 1--9 are the blocks that enter the SED sample (BB-1 to BB-9).}
    \label{fig:lc}
\end{figure*}

When the source is faint, the error bars rival the real flux changes, and a generous $p_0$ would produce many blocks that cannot be told apart. We therefore use the strict value $p_0=0.05$. Two checks support this choice: (i) applying the algorithm to 1000 simulated flat light curves that keep the real sampling and errors yields on average only about 0.07 spurious cuts per light curve (at most one in 95\% of the trials), and (ii) once the partition is obtained, the difference in mean flux across each retained boundary is significant when compared with its uncertainty. The resulting partition and the light curves in all bands are displayed in Fig.~\ref{fig:lc}.

\subsection{Choice of epochs}
Within the Bayesian Blocks approach, a block is retained only when MAGIC observed it and a \textit{Swift}-XRT pointing took place within about a day of the MAGIC night chosen for it. For that night we take the faintest one in the 0.2--1~TeV band, so that the SED is anchored to the lowest VHE level reached within the block rather than to a brief brightening. Nine blocks pass these requirements (Table~\ref{tab:bb_mjd}).

For these epochs the GeV spectrum is built from a seven-day interval that includes the selected night and never extends beyond its block; it is centred on the night where the block allows it, and shifted to the block start (BB-3) or end (BB-6) otherwise. The optical and ultraviolet fluxes are averaged over that same interval, while the radio fluxes are taken from the 15-day bins that overlap it. The length of seven days reflects the balance between photon statistics and simultaneity; it is not meant as a physical time scale. An additional 10\% systematic error is attached to the optical, ultraviolet and X-ray points.

\begin{table}
    \centering
    \footnotesize
    \setlength{\tabcolsep}{4pt}
    \begin{tabular}{c c c c}
        \hline
        BB & \makecell{\textit{Fermi}-LAT \\ (MJD)} & \makecell{X-rays \\ (MJD)} & \makecell{VHE $\gamma$ rays \\ (MJD)} \\
        \hline
        BB-1 & 57025.5--57085.5 & 57078.10 & 57077.16 \\
        BB-2 & 57085.5--57148.5 & 57119.94 & 57120.99 \\
        BB-3 & 57148.5--57163.5 & 57149.00 & 57149.98 \\
        BB-4 & 57166.5--57259.5 & 57194.93 & 57194.93 \\
        BB-5 & 57259.5--57379.5 & 57374.50 & 57374.21 \\
        BB-6 & 57379.5--57418.5 & 57418.03 & 57418.06 \\
        BB-7 & 57418.5--57436.5 & 57422.13 & 57422.22 \\
        BB-8 & 57445.5--57496.5 & 57453.06 & 57453.08 \\
        BB-9 & 57496.5--57579.0 & 57513.94 & 57513.94 \\
        \hline
    \end{tabular}
    \caption{The nine blocks of the SED sample and the epochs of the X-ray and VHE data attached to each. The first column of dates gives the entire block, not the shorter seven-day interval used for the GeV spectrum. The gap between BB-3 and BB-4 is a 3-day block with no XRT pointing within a day of its faintest MAGIC night; other blocks lacking either instrument are likewise left out.}
    \label{tab:bb_mjd}
\end{table}

\section{SSC modelling}
\label{sec:model}
We fit each SED on its own with the one-zone SSC code \textsc{JetSeT} \cite{Tramacere2020,Tramacere2009,Tramacere2011}, where we consider a homogeneous sphere of radius $R$, magnetic field $B$ and an adopted Doppler factor $\delta=25$, so all fitted quantities are conditional on this choice. Its radius follows from the variability time scale, $R=\delta\,c\,t_{\rm var}/(1+z)$, and we treat $t_{\rm var}$ simply as a free parameter that fixes the size, within the range 0.05--7 days. Self-absorption is included, and the photons scattered to high energy are those emitted by synchrotron radiation inside the blob.

The electrons follow a power law below a Lorentz factor $\gamma_0$ and a log-parabola above it (LPPL),
\begin{equation}
    n(\gamma) \propto
    \begin{cases}
        (\gamma/\gamma_0)^{-s}, & \gamma\leq\gamma_0 \\
        (\gamma/\gamma_0)^{-[s + r\log(\gamma/\gamma_0)]}, & \gamma>\gamma_0 .
    \end{cases}
\end{equation}
The choice rests on two arguments. A progressive steepening with energy is what diffusion-type acceleration in a turbulent plasma is expected to imprint on the particles \cite{Massaro2004,Tramacere2011}; and the X-ray spectra of the source, which sample the highest electron energies, are themselves bent. Exploratory fits with a pure power law, a pure log-parabola and a log-parabola with a cutoff were also carried out. The LPPL was the most robust option over the sample, with the pure log-parabola adequate in some epochs.

\begin{table}
    \centering
    \footnotesize
    \setlength{\tabcolsep}{4pt}
    \begin{tabular}{l l}
        \hline
        \textbf{Sampled} & \textbf{Held fixed} \\
        \hline
        $N$, $B$, $t_{\rm var}$ & $\delta=25$, $z=0.0308$ \\
        $s$, $r$, $\gamma_0$ & $\gamma_{\rm min}=10^{3}$, $\gamma_{\rm max}=10^6$ \\
        \hline
    \end{tabular}
    \caption{Parameters of the SSC fits.}
    \label{tab:params}
\end{table}

Table~\ref{tab:params} lists the parameters which are sampled and those that are held fixed. The two bounds of the electron distribution, $\gamma_{\rm min}$ and $\gamma_{\rm max}$, are fixed: the upper one because the data do not constrain it, and the lower one because the radio emission, which would be its main handle, may come from a region larger than the compact SSC zone. For the same reason, the radio points are treated as upper limits. The Doppler factor is set to a commonly used value as it is largely degenerate with the other parameters. A first minimisation provides a starting point, and the posterior is then explored with Markov-chain Monte Carlo. As $B$ and $R$ are known to trade off against each other in SSC fits, we also inspect how each posterior is elongated in the $(R,B)$ space, so that the shift of parameters between neighbouring states can be weighed against the direction of that trade-off.

\section{Status}
\label{sec:outlook}
We have put together one objective chain that leads from the GeV light curve to nine radio-to-TeV SEDs of Mrk~421 in its faintest phase, and from there to an SSC model for each of them. The resulting parameters, the behaviour of the two humps, the importance of Klein--Nishina scattering, and the way the jet's energy divides between electrons and magnetic field will be discussed in a forthcoming paper \cite{Bakshi2026}. Already at this stage the fits indicate that one SSC solution, simply rescaled, cannot reproduce all nine SEDs, which is why a state-by-state treatment is worthwhile.

\section*{Acknowledgements}
We would like to thank the Instituto de Astrof\'isica de Canarias for the excellent working conditions at the Observatorio del Roque de los Muchachos in La Palma. The financial support of the German BMFTR, MPG and HGF; the Italian INFN and INAF; the Swiss National Fund SNF; the grants PID2022-136828NB-C41, PID2022-137810NB-C22, PID2022-138172NB-C41, PID2022-138172NB-C42, PID2022-138172NB-C43, PID2022-139117NB-C41, PID2022-139117NB-C42, PID2022-139117NB-C43, PID2022-139117NB-C44, CNS2023-144504 funded by the Spanish MCIN/AEI/ 10.13039/501100011033 and ``ERDF A way of making Europe''; the Indian Department of Atomic Energy; the Japanese ICRR, the University of Tokyo, JSPS, and MEXT; the Bulgarian Ministry of Education and Science, National RI Roadmap Project D01-135/16.07.2025 and the Academy of Finland grant nr.~320045 is gratefully acknowledged. This work has also been supported by Centros de Excelencia ``Severo Ochoa'' y Unidades ``Mar\'ia de Maeztu'' program of the Spanish MCIN/AEI/ 10.13039/501100011033 (CEX2019-000918-M, CEX2021-001131-S, CEX2024-001441-S, CEX2025-001609-S), by AST22\_00001\_9 with funding from NextGenerationEU funds and by the CERCA institution and grants 2021SGR00426, 2021SGR00607 and 2021SGR00773 of the Generalitat de Catalunya; by the Croatian Science Foundation (HrZZ) Project IP-2022-10-4595 and by the University of Rijeka Project uniri-mzi-25-3 funded by the European Union - NextGenerationEU; by the Deutsche Forschungsgemeinschaft (SFB1491) and by the Lamarr-Institute for Machine Learning and Artificial Intelligence; by the Polish Ministry of Science and Higher Education grant No.~2025/WK/04; by the European Union (ERC/MicroStars, 101076533 and INFRA/ACME, 101131928); by the Brazilian MCTIC, the CNPq Productivity Grant 309053/2022-6 and FAPERJ Grants E-26/200.532/2023 and E-26/211.342/2021; and by the Higher Education and Science Committee of the Republic of Armenia (research project No.~23LCG-1C004).

C. Bakshi gratefully acknowledges the grant from the European Union's Horizon Europe research and innovation programme under grant agreement No 101131928, project ACME, which supports this work.

\printbibliography[title={References}]

\clearpage
\onecolumn
\section*{Full Author List: MAGIC Collaboration}
\scriptsize
\vspace{9mm}
\noindent
K.~Abe\textsuperscript{1},
S.~Abe\textsuperscript{2},
J.~Abhir\textsuperscript{3},
A.~Abhishek\textsuperscript{4},
V.~A.~Acciari\textsuperscript{5},
A.~Aguasca-Cabot\textsuperscript{6},
I.~Agudo\textsuperscript{7},
I.~Albanese\textsuperscript{8},
T.~Aniello\textsuperscript{9},
L.~A.~Antonelli\textsuperscript{9}
% ...

\vspace{10mm}
\noindent
\textsuperscript{1}Japanese MAGIC Group: Department of Physics, Tokai University, Hiratsuka, 259-1292 Kanagawa, Japan,
\textsuperscript{2}Japanese MAGIC Group: Department of Physics, Kyoto University, 606-8502 Kyoto, Japan,
\textsuperscript{3}ETH Z\"urich, CH-8093 Z\"urich, Switzerland,
\textsuperscript{4}Universit\`a di Siena and INFN Pisa, I-53100 Siena, Italy,
\textsuperscript{5}Institut de F\'isica d'Altes Energies (IFAE), The Barcelona Institute of Science and Technology (BIST), E-08193 Bellaterra (Barcelona), Spain,
\textsuperscript{6}Universitat de Barcelona, ICCUB, IEEC-UB, E-08028 Barcelona, Spain,
\textsuperscript{7}Instituto de Astrof\'isica de Andaluc\'ia-CSIC, Glorieta de la Astronom\'ia s/n, 18008, Granada, Spain,
\textsuperscript{8}Universit\`a di Padova and INFN, I-35131 Padova, Italy,
\textsuperscript{9}National Institute for Astrophysics (INAF), I-00136 Rome, Italy,
\textsuperscript{10}Max-Planck-Institut f\"ur Physik, D-85748 Garching, Germany,
\textsuperscript{11}Instituto de Astrof\'isica de Canarias and Dpto. de Astrof\'isica, Universidad de La Laguna, E-38200, La Laguna, Tenerife, Spain,
\textsuperscript{12}Croatian MAGIC Group: University of Zagreb, Faculty of Electrical Engineering and Computing (FER), 10000 Zagreb, Croatia,
\textsuperscript{13}Saha Institute of Nuclear Physics, A CI of Homi Bhabha National Institute, Kolkata 700064, West Bengal, India,
\textsuperscript{14}Centro Brasileiro de Pesquisas F\'isicas (CBPF), 22290-180 URCA, Rio de Janeiro (RJ), Brazil,
\textsuperscript{15}IPARCOS Institute and EMFTEL Department, Universidad Complutense de Madrid, E-28040 Madrid, Spain,
\textsuperscript{16}Japanese MAGIC Group: Institute for Cosmic Ray Research (ICRR), The University of Tokyo, Kashiwa, 277-8582 Chiba, Japan,
\textsuperscript{17}University of Lodz, Faculty of Physics and Applied Informatics, Department of Astrophysics, 90-236 Lodz, Poland,
\textsuperscript{18}Centro de Investigaciones Energ\'eticas, Medioambientales y Tecnol\'ogicas, E-28040 Madrid, Spain,
\textsuperscript{19}Departament de F\'isica, and CERES-IEEC, Universitat Aut\`onoma de Barcelona, E-08193 Bellaterra, Spain,
\textsuperscript{20}Universit\`a di Pisa and INFN Pisa, I-56126 Pisa, Italy,
\textsuperscript{21}INFN MAGIC Group: INFN Sezione di Bari and Dipartimento Interateneo di Fisica dell'Universit\`a e del Politecnico di Bari, I-70125 Bari, Italy,
\textsuperscript{22}Department for Physics and Technology, University of Bergen, Norway,
\textsuperscript{23}Universit\`a di Udine and INFN Trieste, I-33100 Udine, Italy,
\textsuperscript{24}INFN MAGIC Group: INFN Sezione di Torino and Universit\`a degli Studi di Torino, I-10125 Torino, Italy,
\textsuperscript{25}Croatian MAGIC Group: University of Rijeka, Faculty of Physics, 51000 Rijeka, Croatia,
\textsuperscript{26}Universit\"at W\"urzburg, D-97074 W\"urzburg, Germany,
\textsuperscript{27}Technische Universit\"at Dortmund, D-44221 Dortmund, Germany,
\textsuperscript{28}Japanese MAGIC Group: Physics Program, Graduate School of Advanced Science and Engineering, Hiroshima University, 739-8526 Hiroshima, Japan,
\textsuperscript{29}Armenian MAGIC Group: ICRANet-Armenia, 0019 Yerevan, Armenia,
\textsuperscript{30}Croatian MAGIC Group: Josip Juraj Strossmayer University of Osijek, Department of Physics, 31000 Osijek, Croatia,
\textsuperscript{31}Finnish MAGIC Group: Finnish Centre for Astronomy with ESO, Department of Physics and Astronomy, University of Turku, FI-20014 Turku, Finland,
\textsuperscript{32}University of Geneva, Chemin d'Ecogia 16, CH-1290 Versoix, Switzerland,
\textsuperscript{33}Inst. for Nucl. Research and Nucl. Energy, Bulgarian Academy of Sciences, BG-1784 Sofia, Bulgaria,
\textsuperscript{34}INFN MAGIC Group: INFN Sezione di Catania and Dipartimento di Fisica e Astronomia, University of Catania, I-95123 Catania, Italy,
\textsuperscript{35}Finnish MAGIC Group: Space Physics and Astronomy Research Unit, University of Oulu, FI-90014 Oulu, Finland,
\textsuperscript{36}Japanese MAGIC Group: Institute for Space-Earth Environmental Research and Kobayashi-Maskawa Institute for the Origin of Particles and the Universe, Nagoya University, 464-6801 Nagoya, Japan,
\textsuperscript{37}INFN MAGIC Group: INFN Roma Tor Vergata, I-00133 Roma, Italy,
\textsuperscript{38}Como Lake centre for AstroPhysics (CLAP), DiSAT, Universit\`a dell'Insubria, via Valleggio 11, 22100 Como, Italy,
\textsuperscript{39}Port d'Informaci\'o Cient\'ifica (PIC), E-08193 Bellaterra (Barcelona), Spain,
\textsuperscript{40}Department of Physics, University of Oslo, Norway,
\textsuperscript{41}Dipartimento di Fisica, Universit\`a di Trieste, I-34127 Trieste, Italy,
\textsuperscript{42}Dipartimento di Fisica, Universit\`a di Roma Tor Vergata, Via della Ricerca Scientifica, 1, Roma I-00133, Italy,
\textsuperscript{43}INAF Padova

\end{document}

%% file: gamma26-template.tex
\usepackage[british]{babel}
\usepackage{microtype}
\usepackage{amsmath,amsfonts,amsthm}
\usepackage[svgnames,table]{xcolor}
\definecolor{GammaDarkGreen}{rgb}{0.113,0.278,0.2745}
\definecolor{GammaCharcoal}{rgb}{0.0706, 0.0706, 0.0706}
\definecolor{GammaRed}{HTML}{B71325}
\definecolor{GammaGreen}{HTML}{004846}
\usepackage{booktabs}
\usepackage{lastpage}
\usepackage{graphicx}
\usepackage{enumitem}
\setlist{leftmargin=*,itemsep=0.4ex,parsep=0ex,topsep=0.8ex,partopsep=0ex}
\setlist[itemize]{label=\color{GammaRed}$\triangleright$}
\usepackage{sectsty}
\chapterfont{\normalfont\Large\color{GammaRed}}
\sectionfont{\normalfont\Large\color{GammaRed}}
\subsectionfont{\normalfont\large\color{GammaCharcoal}}
\subsubsectionfont{\normalfont\normalsize\color{GammaGreen}}

\usepackage{subfig}

\usepackage{caption}
\DeclareCaptionLabelFormat{abbrevfig}{\color{GammaRed}Fig.\ #2}
\DeclareCaptionLabelFormat{abbrevtab}{\color{GammaRed}Tab.\ #2}
\usepackage[pdftex]{hyperref}
\pdftrailerid{}
\hypersetup{colorlinks=true,linkcolor=GammaDarkGreen,citecolor=GammaDarkGreen,filecolor=GammaDarkGreen,urlcolor=GammaDarkGreen}

\addto\extrasenglish{%
}

\usepackage{geometry}
\usepackage[utf8]{inputenc}
\usepackage[T1]{fontenc}
\IfFileExists{nimbusmononarrow.sty}{\usepackage{nimbusmononarrow}}{}
\usepackage{tgheros}
\usepackage{sansmath}
\usepackage{fancyhdr}
\usepackage{titling}

\newcommand{\authorstyle}[1]{{\large\color{GammaCharcoal}#1}}
\newcommand{\institution}[1]{{\footnotesize\itshape\color{GammaDarkGreen}#1\/}}
\newcommand{\onbehalf}[1]{{\large\color{GammaCharcoal}#1}}

\pretitle{%
    \noindent
    \begin{minipage}[t]{0.63\textwidth}\vspace{20pt}
        \LARGE\color{GammaRed}
}

\posttitle{%
    \end{minipage}%
    \hfill
    \begin{minipage}[t]{0.33\textwidth}\vspace{-50pt}
        \raggedleft
        \includegraphics[width=\linewidth]{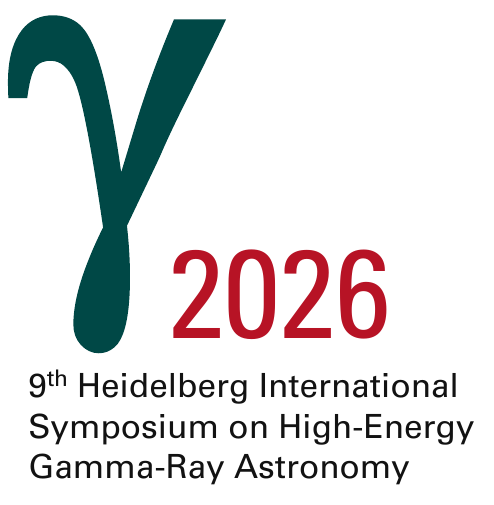}
    \end{minipage}%
}

\preauthor{\color{GammaDarkGreen}}
\postauthor{}
\predate{\begin{flushleft}\large\color{GammaRed}}
\postdate{\par\end{flushleft}}

\usepackage{lettrine}
\usepackage{xstring}
\newcommand{\initial}[1]{\lettrine[lines=2,findent=4pt,nindent=0pt]{\color{GammaRed}\emph{#1}}{}}
\newcommand{\lettrineabstract}[1]{\StrLeft{#1}{1}[\firstletter]\initial{\firstletter}\emph{{\StrGobbleLeft{#1}{1}}}}

\usepackage[backend=bibtex,style=numeric-comp,sorting=none,giveninits=true,citestyle=numeric]{biblatex}
\usepackage[autostyle=true]{csquotes}